\documentclass[11pt]{article}
\usepackage[margin=1in]{geometry}
\usepackage[T1]{fontenc}
\usepackage{lmodern,amsmath,amssymb,amsthm,booktabs,float}
\usepackage[round,authoryear]{natbib}
\usepackage{bibunits}
\usepackage{graphicx,xcolor}
\usepackage{hyperref}
\makeatletter
\let\@extra@b@citeb\@bibunitname
\let\@extra@binfo\@bibunitname
\makeatother

\newtheorem{theorem}{Theorem}

\newcommand{\PP}{\mathcal P}

\newif\ifreviewchanges
\reviewchangesfalse
\definecolor{reviewpink}{RGB}{194,44,117}

\title{Fair confidence bands for rough functional data}
\author{Patrick Bastian\\
\small Department of Mathematics, Ruhr-Universit\"at Bochum,\\
\small Universit\"atsstra{\ss}e 150, 44801 Bochum, Germany\\
\small \texttt{patrick.bastian@rub.de}}
\date{}

\begin{document}
\begin{bibunit}[abbrvnat]
\maketitle

\begin{abstract}
We propose two approaches to constructing fair simultaneous confidence bands for functional means, based on discrete threshold crossings and a multiplier bootstrap, respectively. Both achieve uniform asymptotic validity without requiring smooth error paths or a functional central limit theorem. The crossing approach requires no resampling for calibration, needing only estimates of the correlations between neighbouring grid points. It recovers Gaussian Kac-Rice calibration under suitable regularity conditions. Its bands have parametric width if and only if the associated standardized Gaussian process has finite length in its canonical metric, whereas Gaussian boundedness suffices for the multiplier bands. Simulations illustrate this distinction and demonstrate substantial computational savings for the crossing approach.
\end{abstract}
\noindent\textit{Key words.} Confidence band, false positive rate balance, functional data, Gaussian approximation, multiplier bootstrap.

\section{Introduction}

Constructing simultaneous confidence bands for mean and regression functions is a longstanding problem in functional data analysis. Following \cite{liebl:reimherr:2023} we are concerned with some of their weaknesses which they aptly summarize as "suffer(ing) from one of several major drawbacks: they are computationally expensive, they result in bands that are very conservative, they cannot be used in the case of fragmentary functional data, or they can only be interpreted globally - not locally." They then propose a completely different approach based on crossings and Kac-Rice formulas. They also single out two particularly desirable qualities of their method: Fairness and no reliance on estimating the full covariance function (which enables use for fragmentary functional data). Here fairness means balancing the false positive rate fairly along the domain the parameter of interest is defined on, we give a precise definition later. 

For functional means, the approach of \citet{liebl:reimherr:2023} relies on a functional central limit theorem and smoothness of the limiting process. We propose two approaches that dispense with both requirements by exploiting smoothness of the parameter rather than the estimation error. Our assumptions include slightly more than two finite moments of the error sup-norm and uniform boundedness of the expected supremum norm of the associated standardized Gaussian process. The first approach is a discrete analogue of their crossing method, avoiding derivative estimation and recovering their constant-threshold Gaussian calibration asymptotically under suitable regularity conditions. The second uses a multiplier bootstrap. We characterize the difference geometrically: while Gaussian boundedness suffices for the multiplier band to attain parametric width, the crossing band attains this width if and only if the associated standardized Gaussian process has finite canonical length.

Before we delve into the presentation we first review the current state of the literature on simultaneous inference in functional data analysis more carefully. One of the earliest works is \cite{faraway:1997}, proposing bootstrap bands for functional regression. Subsequent work established the corresponding asymptotic theory, for example for nonparametric regression with functional data \cite{degras:2011} and for the mean of densely observed curves \cite{cao:yang:todem:2012}. A complementary approach based on interval-wise-testing is given in \cite{Pini:Vantini:2016}, while \cite{dette:kokot:aue:2020}  and \cite{telschow:davenport:schwartzman:2022} propose multiplier
bootstrap methods to construct simultaneous bands for differences of mean functions and for functions of moments, respectively. Functional principal component methods have also been used to construct
simultaneous bands for individual trajectories \cite{yao:muller:wang:2005},
with \cite{goldsmith:greven:crainiceanu:2013} accounting for uncertainty
in the estimated principal components. \cite{choi:reimherr:2018} showed that confidence regions based on a limited number of principal components can miss the full curve with probability one. To fix this they proposed a geometric approach to constructing simultaneous bands for the full curve. \cite{sun:cai:hu:2026} construct confidence bands for partially observed functional data. \cite{bastian:kutta:2026} consider the same problem under more general assumptions, and most closely related to the present work, also eschew relying on a functional central limit theorem.

\section{Regional calibration on a grid}
We restrict attention to independent observations. Extensions to dependent data and other smooth functional parameters are possible given suitable asymptotically linear representations. We do not pursue these extensions here to focus the discussion.\\

Let $\mathcal P$ be some family of probability laws on $C([0,1])$. We observe independent copies $X_1,...,X_n \sim X_P \in C([0,1]), P \in \mathcal P$ with mean function $\mu=\mu_P\in C([0,1])$ and covariance function $\sigma(\cdot,\cdot)=\sigma_P(\cdot,\cdot) \in C([0,1]^2)$. For its diagonal we write $\sigma^2(\cdot)=\sigma(\cdot,\cdot)\in C([0,1])$.  We assume that the observations are available on a grid $0=t_1<...<t_m=1$. For observations contaminated by measurement error our approach is easily adaptable by replacing the empirical mean by a smoothed version.  

Fix a partition $0=a_0<\cdots<a_K=1$ and write $I_k=[a_{k-1},a_k]$.
Following \cite{liebl:reimherr:2023}, we call a band $C_n(\cdot)$
\emph{asymptotically fair} on this partition if, for each $k$,
\[
  \limsup_{n\to\infty}\sup_{P\in\mathcal P}
  P\bigl\{\mu_P(t)\notin C_n(t)\ \text{for some }t\in I_k\bigr\}
  \le \alpha |I_k|.
\]
For a fair $C_n$ each interval receives a share of the total error budget $\alpha$
proportional to its length, giving it local interpretability. 

Let $\hat \mu_n$ be the empirical mean. The key insight underlying our construction is that for sufficiently smooth mean functions $\mu$ we do not require convergence of the full process $\sqrt{n}(\hat \mu_n-\mu)$ in $C([0,1])$ to construct valid bands; it suffices to establish uniform coverage over the grid $t_1,...,t_m$ provided that the grid is sufficiently dense. We formulate this with the help of a projection operator, let $\mathcal I_m:C([0,1])\to R^m\subset C([0,1])$ denote the projection onto the linear interpolation over the grid $t_1,...,t_m$ and assume that
\[
    \sup_{P\in \mathcal P}\|\mu_P-\mathcal I_m\mu_P\|_\infty \leq b_m.
\]
For example, if $\mu_P$ is $\alpha$-Hölder continuous with Hölder constant  $C$ independent of $P$ we have $b_m=Ch_m^\alpha$ where $h_m:=\max_{2 \leq i \leq m}|t_i-t_{i-1}|$ is the largest spacing of the grid - see \cite{bastian:kutta:2026} for a more extensive discussion of this point in the context of partially observed data. We further weaken their assumptions and, more importantly, provide fair confidence bands. The two constructions we propose are both based on an approximation of the following type: Let $S_{nj}=\sqrt{n}(n^{-1}\sum_{i=1}^nX_i(t_j)-\mu_P(t_j))/\sigma(t_j)$ and let $G_P$ denote the centered Gaussian process with covariance function $\sigma_P(s,t)/(\sigma_P(s)\sigma_P(t))$. Then, under mild assumptions (see Theorem \ref{thm:main} below), we have that
\begin{equation}
 \max_{k\le K}\sup_{P\in\PP}\sup_{z\in\mathbb R}
 \left|P\!\left(\max_{j\in J_k}|S_{nj}|\le z\right)-
       P\!\left(\max_{j\in J_k}|G_P(t_j)|\le z\right)\right|=o(1),
 \label{eq:gap}
\end{equation}
where $J_k=\{j:t_j \in I_k\}$.

Both methods use \eqref{eq:gap} to choose a critical value $q_k$ for
each interval $I_k$. Write $\alpha_k=\alpha|I_k|$, let
$\hat\sigma^2(t_j)=n^{-1}\sum_{i=1}^n\{X_i(t_j)-\hat\mu_n(t_j)\}^2$,
and denote the sample correlation between the observations at $t_j$ and
$t_\ell$ by $\hat\rho_{j\ell}$. Given the data, let
$Z^*=(Z_1^*,\ldots,Z_m^*)$ be a centered Gaussian vector with
correlation matrix $(\hat\rho_{j\ell})$ and unit marginal variances.
We write $P^*$ for its conditional law and note that it approximates the law of $G_P$ when $\hat \rho_{jl}$ is consistent. In practice we thus seek, for each $I_k$, a 
critical value $q_k$ such that
\[
  P^*\!\left(\max_{j\in J_k}|Z_j^*|>q_k\right)\leq\alpha_k,
\]
For either method presented below, we assume that the partition boundaries are grid points (if this is not the case include the nearest grid points outside of each $I_k$, we ignore this to ease notation) and set $c_j=\max_{k:\,t_j\in I_k}q_k$, so that a shared endpoint uses
the larger of its two critical values. The lower and upper confidence bands at
$t_j$ are then given by $\hat\mu_n(t_j)\mp c_j\hat\sigma(t_j)/\sqrt n$. To obtain the band on $[0,1]$, we linearly interpolate between successive grid points. By the union bound (and some further approximation arguments) this yield fairness for the resulting bands (see Theorem \ref{thm:main}). Let us now describe two different ways of choosing $q_k$.

\paragraph{Discrete crossings.}
Our first approach uses a simple observation and - as we will see - is essentially the discrete analogue of the method in \cite{liebl:reimherr:2023}. Write $J_k=\{\ell_k,\ldots,r_k\}$. If $|Z_j^*|$ exceeds a threshold $q$
somewhere on $I_k$, then it either exceeds $q$ at the first grid point
or crosses from at most $q$ to above $q$ between two successive grid
points. By the union bound,
\[
  P^*\!\left(\max_{j\in J_k}|Z_j^*|>q\right)
  \leq 2\{1-\Phi(q)\}
    +\sum_{j=\ell_k+1}^{r_k}
      P^*\!\left(|Z_{j-1}^*|\leq q,\ |Z_j^*|>q\right)
  =:D_k(q).
\]
We take $q_k^{\rm C}$ to be the smallest $q\geq0$ for which
$D_k(q)\leq\alpha_k$. Since each summand depends only on $\hat\rho_{j-1,j}$, calibration requires neither estimation of the full covariance function nor of its derivatives, and involves no resampling, making the approach amenable to fragmentary functional data. The trade off is potential conservatism, as we will illustrate in Theorem \ref{thm:main} that gives necessary and sufficient conditions for these  bands to attain the parametric root-$n$ bandwidth.

\paragraph{Multiplier bootstrap.}
Our second approach exploits the full correlation structure through a multiplier bootstrap. This is computationally more demanding but, as we show below, avoids the loss of parametric width that can occur with crossing-based calibration for rough processes. Draw independent standard normal variables $\xi_1,\ldots,\xi_n$ and set
\[
  Z_j^*=\frac{1}{\sqrt n\,\hat\sigma(t_j)}
    \sum_{i=1}^n \xi_i\{X_i(t_j)-\hat\mu_n(t_j)\},
  \qquad j=1,\ldots,m.
\]
For each draw we record $\max_{j\in J_k}|Z_j^*|$ for every $k$ and take $q_k^{\rm M}$ to be the conditional $(1-\alpha_k)$-quantile of this maximum, estimated in practice by its empirical bootstrap quantile. Since $D_k$ bounds the exceedance probability from above,
the conditional quantiles satisfy $q_k^{\rm M}\leq q_k^{\rm C}$.\\

\begin{theorem}\label{thm:main}
Fix $\alpha\in(0,1)$ and a partition $0=a_0<\cdots<a_K=1$. Suppose
that $m=m_n\leq Cn^\kappa$ for some constants $C,\kappa>0$ and that
$\inf_{P\in\mathcal P}\inf_{t\in[0,1]}\sigma_P(t)>0$. Assume that
each $G_P$ is separable and that, for some $\delta>0$,
\[
  \sup_{P\in\mathcal P}
  \mathbb E_P\|X_P-\mu_P\|_\infty^{2+\delta}<\infty,
  \qquad
  \sup_{P\in\mathcal P}\mathbb E\|G_P\|_\infty<\infty.
\]
Assume further that the grid is sufficiently dense in the sense that
\begin{align}
  \sqrt n\,\sup_{P\in\mathcal P}
  \|\mu_P-\mathcal I_m\mu_P\|_\infty \longrightarrow 0.
  \label{eq:grid-approximation}
\end{align}
Let $C_n^{\rm C}$ and $C_n^{\rm M}$ be the bands obtained by linearly
interpolating the lower and upper grid limits for discrete crossings
and the multiplier bootstrap, respectively. Then, for either band $C_n$ and each $k=1,\ldots,K$,
\[
  \limsup_{n\to\infty}\sup_{P\in\mathcal P}
  P\bigl\{\mu_P(t)\notin C_n(t)\ \text{for some }t\in I_k\bigr\}
  \leq \alpha |I_k|.
\]
Thus both bands are asymptotically fair on the given partition. Moreover, the maximal width of the multiplier band satisfies
\[
  \sup_{t\in[0,1]}\operatorname{length}\bigl(C_n^{\rm M}(t)\bigr)
  = O_P(n^{-1/2})
\]
uniformly over $P\in\mathcal P$. Suppose further that $h_m\to0$. Let
\[
  L_{P,k}=\sup_{\Pi}
  \sum_{j=2}^{|\Pi|}
  \{\mathbb E|G_P(s_j)-G_P(s_{j-1})|^2\}^{1/2}
\]
denote the length of $G_P$ in its canonical metric on $I_k$,
where the supremum is taken over all partitions
$\Pi=\{s_1,\ldots,s_{|\Pi|}\}$ of $I_k$.
Then, for each fixed $P\in\mathcal P$ and $k$,
$q_k^{\rm C}\to_P q_{P,k}$, where $q_{P,k}$ is the unique
solution of
\[
  2\{1-\Phi(q)\}+\frac{L_{P,k}}{\pi}e^{-q^2/2}
  =\alpha_k
\]
if $L_{P,k}<\infty$, and $q_{P,k}=\infty$ otherwise.
In particular, the width bound
\[
  \sup_{t\in[0,1]}\operatorname{length}(C_n^{\rm C}(t))
  =O_P(n^{-1/2})
\]
holds uniformly over $\mathcal P$ if and only if
$\sup_{P\in\mathcal P}\max_{1\leq k\leq K}L_{P,k}<\infty$.
If $t\mapsto G_P(t)$ is absolutely continuous as a map into
$L^2$, then
\[
  L_{P,k}=\int_{I_k}
  \{\mathbb E|G_P'(t)|^2\}^{1/2}\,dt,
\]
and consequently $q_k^{\rm C}-q_{P,k}^{\rm KR}\to_P0$,
where $q_{P,k}^{\rm KR}$ is the constant-threshold Gaussian
Kac--Rice critical value of \citet{liebl:reimherr:2023}.

\end{theorem}
The above theorem makes the connection between our crossing approach and that of \cite{liebl:reimherr:2023} explicit and identifies the precise regularity condition needed for the crossing-based approach to attain the parametric band-widths. A generic class of examples which have infinite length but still satisfy the conditions required for the bootstrap bands to have parametric width are fractional Brownian motions, for which one can show that the crossing bands diverge from the parametric rate at $\sqrt{\log(n)}$ rate in the present setting. 

Some remarks on the assumptions are in order. The polynomial restriction on $m_n$ is mild as $\kappa$ is arbitrary. Separability is mild and uniform boundedness of the expected sup-norm of $G_P$ can be characterized explicitly (see \cite{talagrand:2021}); a simple sufficient condition is uniform H\"older regularity of the covariance kernel of the errors. Although our formal model assumes continuous curves, the grid-based coverage argument does not require continuous error paths. One noteworthy feature is that we do not require a functional central limit theorem in $C([0,1])$; see \cite{Hahn:1977} for examples where such convergence fails but that satisfy our assumptions. For an equidistant grid with $m_n \sim n^{\gamma}$ a simple sufficient condition for \eqref{eq:grid-approximation} is $\beta$-Hölder continuity with $\beta>1/(2\gamma)$ - the present formulation makes accounting for varying local smoothness possible.

\paragraph{Optimized multiplier band.}
The multiplier band uses a constant critical value $q_k^M$ in the interior of each
$I_k$. We can also allow the critical value to vary within an interval and
choose its shape to minimize the integrated width of the band. We give one possible construction for illustration. The numerical results suggest little practical benefit, so we do not develop its theory here.

Starting from the quantiles $q_k^{\rm M}$ defined above, we consider
\[
  c_j(\theta)
  = \max_{k:\,j\in J_k} q_k^{\rm M}
    + \sum_{r=1}^9 \theta_r b_r(t_j),
  \qquad j=1,\ldots,m.
\]
The coefficients $\theta_1,\ldots,\theta_9$ determine the size and the piecewise linear hat functions
$b_r$ the shape and location of the adjustment (they are centered on $0,1/8,...1$). We choose the coefficients $\theta_r$
to minimize the integrated band width subject to the coverage constraint
on each $I_k$; at $t_j$ the width is $2\hat\sigma(t_j)c_j(\theta)/\sqrt n$. By piecewise linearity its integral over
$[t_j,t_{j+1}]$ therefore equals $t_{j+1}-t_j$ times the average
of the widths at $t_j$ and $t_{j+1}$. Summing over the grid cells
and omitting the common factor $2/\sqrt n$, we therefore minimize
\begin{equation}
  \sum_{j=1}^m w_j\hat\sigma(t_j)c_j(\theta),
  \qquad
  w_j=\frac{1}{2}
  \begin{cases}
    t_2-t_1,         & j=1,\\
    t_{j+1}-t_{j-1}, & 1<j<m,\\
    t_m-t_{m-1},     & j=m.
  \end{cases}
\end{equation}
under the constraint 
\begin{align}
   F_k(\theta)=P^*\!\left\{|Z_j^*|\le c_j(\theta)\ \text{for every }j\in J_k\right\}\ge 1-\alpha|I_k|, \quad k=1,...,K
 \label{eq:exceedance-probs}
\end{align}
Note that the objective is affine while the constraint sets are convex because Gaussian distributions are log-concave:
if two adjustments \(\theta,\tilde \theta\) both satisfy, then for every \(\lambda\in[0,1]\),
\[
F_k\bigl((1-\lambda)\theta+\lambda\tilde \theta\bigr)
\ge F_k(\theta)^{1-\lambda}F_k(\tilde \theta)^\lambda
\ge 1-\alpha|I_k|
\]
One can therefore use sequential quadratic programming to obtain solutions to this minimization problem. 
In the simulations we will use the SLSQP algorithm of
\citet{kraft:1988}, as implemented in \texttt{scipy.optimize.minimize}. 

\section{Simulation study}
We generate independent curves from the model
\[
  X_i(t)=8(t-1/2)^2+S_iY_i(t),\qquad 0\leq t\leq1,
\]
and observe each sample on four nested grids. $Y_i$ will determine the smoothness and $S_i$ the heavyness of the tail. The grids have 129, 513, 2049 and 8193 equally spaced points. Each grid contains every fourth
point of the next finer grid. 

We consider four different smoothness choices. In the first model the paths are analytic and
\[
  Y_i(t)=0.6Z_{i0}+0.8Z_{i1}\cos(\omega t)
                   +0.8Z_{i2}\sin(\omega t),
\]
where $\omega=3\pi/2$ and $Z_{i0},Z_{i1},Z_{i2}$ are independent standard normal variables.
In the remaining three models we take
$Y_i(t)=0.7Z_{i0}+B_{i,H}(t)$, where $B_{i,H}$ is a standard fractional
Brownian motion independent of $Z_{i0}$. We consider $H=1/2$ (Brownian
motion), $H=0.25$ and $H=0.10$. The random intercept ensures that the variance is positive
at $t=0$. The pointwise variance is one in the analytic model
and $0.49+t^{2H}$ in the other three models. 

For the tails we set $S_i=1$ to obtain light tailed Gaussian marginals, and for heavy-tailed errors we take
$S_i=(0.5/U_i)^{1/2}$ with $U_i\sim\chi^2_{2.5}$ independent of $Y_i$ so that we obtain $t_{2.5}$-distributed marginals. Since $\mathrm{E}(S_i^2)=1$, the covariance function is unchanged but the absolute moments are finite only for orders less than $2.5$.

To evaluate the fairness of the proposed methods we use four equal intervals and $\alpha=0.05$, so that the nominal
coverage probabilities are $95\%$ on $[0,1]$ and $98.75\%$ on each
quarter. We also include a comparison to \cite{liebl:reimherr:2023} for which we use the authors' \texttt{ffscb} implementation in $R$ with \texttt{type="FFSCB.t"} and $n-1$ degrees of freedom. Our bootstrap method uses $8191$ multiplier draws to construct the quantiles.

\begin{table}[!t]
\centering
\caption{Empirical coverage (\%) for Gaussian and Student $t_{2.5}$ errors.
Each entry gives coverage on $[0,1]$ followed by the smallest of the four
quarterly coverage probabilities. The respective targets are $95\%$ and
$98.75\%$.}
\label{tab:coverage}
\footnotesize
\setlength{\tabcolsep}{1.5pt}
\setlength{\arrayrulewidth}{0.3pt}
\resizebox{\linewidth}{!}{\begin{tabular}{@{}lr|r|r|r@{\hspace{9pt}}r|r|r|r@{}}
\toprule
& \multicolumn{4}{c}{Gaussian errors}
& \multicolumn{4}{c}{Student $t_{2.5}$ errors} \\
\cmidrule(lr){2-5}\cmidrule(l){6-9}
Method
& \multicolumn{1}{r}{$m=129$}
& \multicolumn{1}{r}{$513$}
& \multicolumn{1}{r}{$2049$}
& \multicolumn{1}{r@{\hspace{9pt}}}{$8193$}
& \multicolumn{1}{r}{$m=129$}
& \multicolumn{1}{r}{$513$}
& \multicolumn{1}{r}{$2049$}
& \multicolumn{1}{r@{}}{$8193$} \\
\midrule
\multicolumn{9}{@{}l}{\textit{$n=100$, analytic}} \\
LR & 96.79/98.72 & 96.78/98.72 & 96.78/98.71 & 96.78/98.71
                & 96.64/98.68 & 96.62/98.68 & 96.62/98.68 & 96.62/98.68 \\
Crossings       & 96.23/98.49 & 96.22/98.48 & 96.22/98.47 & 96.22/98.47
                & 95.99/98.35 & 95.96/98.33 & 95.96/98.32 & 95.96/98.32 \\
Multiplier      & 96.22/98.50 & 96.21/98.49 & 96.21/98.48 & 96.21/98.48
                & 95.98/98.37 & 95.95/98.35 & 95.95/98.35 & 95.95/98.35 \\
Optimized       & 95.87/98.49 & 95.86/98.48 & 95.86/98.48 & 95.86/98.48
                & 95.63/98.42 & 95.61/98.41 & 95.61/98.41 & 95.61/98.41 \\
\addlinespace[3pt]
\multicolumn{9}{@{}l}{\textit{$n=100$, Brownian}} \\
LR & 97.97/99.10 & 98.68/99.42 & 99.21/99.65 & 99.55/99.81
                & 98.59/99.39 & 99.18/99.63 & 99.60/99.83 & 99.83/99.93 \\
Crossings       & 98.04/99.12 & 98.74/99.43 & 99.21/99.64 & 99.52/99.80
                & 98.65/99.41 & 99.23/99.64 & 99.60/99.82 & 99.81/99.92 \\
Multiplier      & 96.82/98.49 & 96.77/98.47 & 96.75/98.47 & 96.75/98.47
                & 97.48/98.90 & 97.44/98.90 & 97.44/98.89 & 97.43/98.89 \\
Optimized       & 96.77/98.50 & 96.75/98.50 & 96.75/98.50 & 96.74/98.50
                & 97.46/98.90 & 97.41/98.89 & 97.41/98.90 & 97.41/98.90 \\
\addlinespace[3pt]
\multicolumn{9}{@{}l}{\textit{$n=100$, fractional Brownian, $H=0.25$}} \\
LR & 97.76/99.01 & 98.65/99.40 & 99.25/99.66 & 99.62/99.83
                & 98.77/99.55 & 99.35/99.73 & 99.71/99.87 & 99.89/99.95 \\
Crossings       & 97.99/99.07 & 98.72/99.41 & 99.25/99.65 & 99.56/99.79
                & 98.91/99.57 & 99.40/99.73 & 99.70/99.86 & 99.86/99.93 \\
Multiplier      & 96.26/98.36 & 96.17/98.32 & 96.04/98.25 & 96.01/98.21
                & 97.64/99.05 & 97.51/99.07 & 97.51/99.05 & 97.46/99.01 \\
Optimized       & 96.25/98.36 & 96.17/98.34 & 96.06/98.29 & 96.01/98.24
                & 97.65/99.09 & 97.53/99.08 & 97.52/99.06 & 97.50/99.03 \\
\addlinespace[3pt]
\multicolumn{9}{@{}l}{\textit{$n=100$, fractional Brownian, $H=0.10$}} \\
LR & 97.46/98.92 & 98.32/99.24 & 98.97/99.52 & 99.36/99.69
                & 98.58/99.42 & 99.17/99.67 & 99.55/99.81 & 99.78/99.91 \\
Crossings       & 97.63/98.94 & 98.29/99.20 & 98.83/99.44 & 99.17/99.59
                & 98.67/99.48 & 99.13/99.67 & 99.46/99.78 & 99.66/99.86 \\
Multiplier      & 96.09/98.30 & 95.90/98.19 & 95.70/98.06 & 95.48/97.96
                & 97.45/99.01 & 97.43/98.96 & 97.29/98.87 & 97.22/98.82 \\
Optimized       & 96.10/98.33 & 95.93/98.21 & 95.74/98.09 & 95.51/97.96
                & 97.47/99.00 & 97.47/98.98 & 97.35/98.91 & 97.27/98.85 \\
\addlinespace[3pt]
\multicolumn{9}{@{}l}{\textit{$n=200$, analytic}} \\
LR & 96.58/98.64 & 96.56/98.62 & 96.56/98.62 & 96.55/98.62
                & 96.91/98.69 & 96.89/98.68 & 96.88/98.68 & 96.88/98.68 \\
Crossings       & 96.56/98.63 & 96.54/98.62 & 96.54/98.62 & 96.54/98.61
                & 96.92/98.71 & 96.91/98.70 & 96.91/98.69 & 96.91/98.69 \\
Multiplier      & 96.53/98.63 & 96.52/98.62 & 96.52/98.61 & 96.52/98.61
                & 96.93/98.70 & 96.91/98.69 & 96.91/98.68 & 96.91/98.68 \\
Optimized       & 96.19/98.63 & 96.18/98.62 & 96.17/98.62 & 96.17/98.62
                & 96.53/98.65 & 96.53/98.64 & 96.53/98.63 & 96.52/98.64 \\
\addlinespace[3pt]
\multicolumn{9}{@{}l}{\textit{$n=200$, Brownian}} \\
LR & 97.85/99.02 & 98.56/99.37 & 99.14/99.62 & 99.50/99.79
                & 98.56/99.33 & 99.14/99.60 & 99.54/99.79 & 99.79/99.90 \\
Crossings       & 98.28/99.23 & 98.90/99.52 & 99.35/99.72 & 99.63/99.85
                & 98.92/99.49 & 99.38/99.71 & 99.70/99.85 & 99.87/99.94 \\
Multiplier      & 97.10/98.66 & 97.07/98.66 & 97.07/98.65 & 97.06/98.65
                & 97.93/99.06 & 97.90/99.06 & 97.92/99.06 & 97.92/99.06 \\
Optimized       & 97.05/98.68 & 97.03/98.67 & 97.03/98.67 & 97.03/98.67
                & 97.90/99.06 & 97.87/99.07 & 97.88/99.07 & 97.88/99.06 \\
\addlinespace[3pt]
\multicolumn{9}{@{}l}{\textit{$n=200$, fractional Brownian, $H=0.25$}} \\
LR & 97.55/98.92 & 98.44/99.30 & 99.12/99.60 & 99.54/99.79
                & 98.23/99.32 & 98.93/99.59 & 99.45/99.77 & 99.76/99.89 \\
Crossings       & 98.25/99.21 & 98.94/99.52 & 99.42/99.74 & 99.69/99.86
                & 98.81/99.56 & 99.32/99.73 & 99.68/99.86 & 99.87/99.94 \\
Multiplier      & 96.66/98.55 & 96.59/98.51 & 96.54/98.50 & 96.54/98.49
                & 97.38/98.95 & 97.30/98.93 & 97.20/98.92 & 97.20/98.91 \\
Optimized       & 96.66/98.57 & 96.60/98.53 & 96.55/98.53 & 96.53/98.50
                & 97.39/98.95 & 97.28/98.92 & 97.24/98.92 & 97.22/98.91 \\
\addlinespace[3pt]
\multicolumn{9}{@{}l}{\textit{$n=200$, fractional Brownian, $H=0.10$}} \\
LR & 97.12/98.72 & 98.01/99.08 & 98.67/99.38 & 99.14/99.58
                & 97.96/99.15 & 98.84/99.53 & 99.37/99.74 & 99.64/99.86 \\
Crossings       & 97.95/99.06 & 98.61/99.36 & 99.09/99.56 & 99.41/99.72
                & 98.64/99.43 & 99.25/99.69 & 99.60/99.84 & 99.77/99.91 \\
Multiplier      & 96.47/98.45 & 96.42/98.42 & 96.38/98.41 & 96.21/98.30
                & 97.37/98.93 & 97.54/99.04 & 97.58/99.04 & 97.55/99.03 \\
Optimized       & 96.48/98.49 & 96.40/98.41 & 96.39/98.40 & 96.23/98.32
                & 97.36/98.92 & 97.58/99.04 & 97.59/99.04 & 97.59/99.02 \\
\bottomrule
\end{tabular}}
\end{table}
For the optimized version we need to specify how we check \eqref{eq:exceedance-probs}. For this purpose we draw $4096$ independent Gaussian multiplier vectors
and divide each by its Euclidean norm to obtain its direction. For each
direction and each interval $I_k$, we determine how large the length of
the vector must be for $|Z_j^*|$ to exceed $c_j(\theta)$ at some
$j\in J_k$. Since the length of a standard Gaussian vector in
$\mathbb R^n$ has a $\chi_n$ distribution and is independent of its
direction, we estimate the exceedance probability on $I_k$ by averaging
the corresponding $\chi_n$ tail probabilities over the $4096$ directions.
We use the same directions for all candidate values of $\theta$ to reduce the computational load.

We will evaluate coverage rates for sample sizes $n \in \{100,200\}$. This results in 64 settings in total. To reduce the computational cost of repeatedly
constructing the bands, we use nested Monte Carlo simulation
\citep[Section~9.1]{giles:2015}. Details on this are given in Appendix \ref{sec:sim-evaluation}, we use 320 outer and 512 inner loops.

Table~\ref{tab:coverage} reports coverage on $[0,1]$ and on the least-covered quarter. Across all settings the results of \citet{liebl:reimherr:2023} and our discrete crossings are very similar. The results agree with the characterization in Theorem~\ref{thm:main}. For analytic errors, which have finite canonical length, coverage is largely insensitive to grid refinement. For fractional Brownian errors, the crossing-based methods become increasingly conservative as the grid is refined, whereas the multiplier bands are much less sensitive to grid resolution, reflecting the characterization of parametric bandwidth given in Theorem \ref{thm:main}. This is particularly apparent for the combination of rougher parts with heavy-tailed errors where the estimated coverage of the least-covered quarter was closest to $98.75\%$ for the bootstrap based approaches. For errors with lighter tails the bootstrap based approach can sometimes be a bit too liberal on the quarters, but it retains global coverage. 

The widths of \cite{liebl:reimherr:2023} and our crossing based band were also very similar, for instance for $H=0.10, n=200, m=8193$ they differ by $2.8\%$ on average.
In this setting the bootstrap bands were,  on average, $13.4\%$ thinner than the \cite{liebl:reimherr:2023} bands, a trend that generally held up across different settings. Optimizing the multiplier band saved a further
$0.14\%$ in mean width. The gain from optimization was similarly small throughout
the whole study, reaching about $1\%$ savings in width for analytic paths and at most
$0.31\%$ for rough paths.

We also timed the three methods. Over 16 data sets of size $n=200$ and a grid of size $8193$ the median time to construct
one band was $0.026$ seconds for discrete crossings, $0.68$
seconds for the regional bootstrap with 8191 multiplier draws, and
$1.15$ seconds for \cite{liebl:reimherr:2023}. Similar ratios were present for other scenarios and sample sizes.

\begin{samepage}\section*{Declaration of the use of generative AI and AI-assisted technologies}
During the preparation of this work the author used ChatGPT 
in order to draft outlines, explore mathematical arguments, implement methods, run simulations and search the literature. After using this tool the author reviewed and edited the content as necessary and takes full responsibility for the
content of the publication.
\end{samepage}
\putbib[fair_bands]

\end{bibunit}

\clearpage
\begin{bibunit}[abbrvnat]
\setcounter{section}{0}
\setcounter{table}{0}
\renewcommand{\thesection}{S\arabic{section}}
\renewcommand{\thetable}{S\arabic{table}}
\renewcommand{\theHsection}{supp.\arabic{section}}
\renewcommand{\theHtable}{supp.\arabic{table}}
\pagenumbering{arabic}
\renewcommand{\thepage}{S\arabic{page}}
\pdfbookmark[0]{Supplementary material}{supplement}
\begin{center}
  {\LARGE Supplementary material for \emph{Fair confidence bands for rough functional data}\par}
\end{center}

\section{Proof of Theorem~\ref*{thm:main}}

\begin{proof}
We first prove the Gaussian approximation over the grid and then show that the multiplier bootstrap is asymptotically equivalent to the approximating Gaussian. Afterwards we establish that the approximation over the grid actually leads to valid bands for the whole mean function. Finally we show that the Gaussian approximation also justifies the crossing based approach and that the multiplier bands have the correct width. \\

Throughout, constants denoted by $C$ may change from line to line but do not depend on $P,n,k$, or the
smoothing parameter introduced below. All stochastic orders are uniform
over $P\in\mathcal P$. 

Write
\[
  \zeta_i(t)=\frac{X_i(t)-\mu_P(t)}{\sigma_P(t)},\qquad
  Q_i=\|\zeta_i\|_\infty,\qquad Q=Q_1,\qquad
  Q_G=\sup_{t\in[0,1]}|G_P(t)|.
\]
The moment assumption and the positive lower bound on $\sigma_P$ give
$\sup_P\mathbb E_P Q^{2+\delta}<\infty$. By \citep[Lemma~2.10.6, p.~60]{talagrand:2021}, applied to both signs of $G_P$ and using separability, we have
\[
  P\bigl(Q_G>\mathbb E Q_G+u\bigr)\leq 2e^{-u^2/2},\qquad u>0.
\]
Since $\sup_{P\in\mathcal P}\mathbb E Q_G<\infty$, integration gives
\[
  \sup_{P\in\mathcal P}\mathbb E Q_G^r<\infty,\qquad 0<r<\infty.
\]

Let $J$ be either one of the sets $J_k$ or the full grid index set
$\{1,\ldots,m\}$. Let $d=2|J|$ and define
\[
  U_i=\bigl((\zeta_i(t_j))_{j\in J},(-\zeta_i(t_j))_{j\in J}\bigr).
\]
Let $V_1,\ldots,V_n$ be independent centered Gaussian vectors,
independent of the $U_i$, each with the same covariance matrix as
$U_i$. Set
\[
  S_n=\frac{1}{\sqrt n}\sum_{i=1}^nU_i,\qquad
  Z_n=\frac{1}{\sqrt n}\sum_{i=1}^nV_i,\qquad
  M(x)=\max_{1\leq j\leq d}x_j.
\]
Then
\[
  M(S_n)=\max_{j\in J}|S_{nj}|,\qquad
  M(Z_n)\stackrel{d}{=}\max_{j\in J}|G_P(t_j)|.
\]

\paragraph{Smoothing the maximum and the threshold.}
We first replace the maximum by a smooth function, and then smooth the
indicator of the event that this function is below a given threshold.
For $\beta>0$, define
\[
  F_\beta(x)=\frac{1}{\beta}
       \log\left(\sum_{j=1}^d e^{\beta x_j}\right).
\]
The elementary bound
\begin{equation}
  M(x)\leq F_\beta(x)\leq M(x)+\frac{\log d}{\beta}
  \label{eq:supp-softmax}
\end{equation}
controls the approximation of the maximum by its smooth version. We recall some useful derivative identities from \cite{chernozhukov:chetverikov:kato:2013} that we can use to control the smoothing of the indicator function. Write
\[
  \pi_j(x)=\frac{e^{\beta x_j}}{\sum_{\ell=1}^d e^{\beta x_\ell}},
  \qquad \delta_{jk}=\mathbf 1\{j=k\}.
\]
Then
\[
\begin{aligned}
  \partial_j F_\beta
    &=\pi_j,\\
  \partial_{jk}F_\beta
    &=\beta(\pi_j\delta_{jk}-\pi_j\pi_k),\\
  \partial_{jk\ell}F_\beta
    &=\beta^2\bigl(\pi_j\delta_{jk}\delta_{j\ell}
      -\pi_j\pi_\ell\delta_{jk}-\pi_j\pi_k\delta_{j\ell}
      -\pi_j\pi_k\delta_{k\ell}+2\pi_j\pi_k\pi_\ell\bigr).
\end{aligned}
\]
Since $\pi_j\geq0$ and $\sum_j\pi_j=1$, these identities imply
\begin{equation}
  \sum_j|\partial_jF_\beta|=1,\qquad
  \sum_{j,k}|\partial_{jk}F_\beta|\leq2\beta,\qquad
  \sum_{j,k,\ell}|\partial_{jk\ell}F_\beta|\leq6\beta^2.
  \label{eq:supp-derivatives}
\end{equation}
See \citet[Appendix~A, Lemma~A.2]{chernozhukov:chetverikov:kato:2013}.

Choose a nonincreasing function $g\in C^3(\mathbb R)$ satisfying
$0\leq g\leq1$, $g(u)=1$ for $u\leq0$, and $g(u)=0$ for $u\geq1$,
with bounded first three derivatives. For $0<\varepsilon<1/4$, let
\[
  L_n=\max\{1,\log d\},\qquad \beta=L_n/\varepsilon,\qquad
  f_{z,\varepsilon}(x)
    =g\left(\frac{F_\beta(x)-z-\varepsilon}{\varepsilon}\right).
\]
Equation~\eqref{eq:supp-softmax} gives
\begin{equation}
  \mathbf 1\{M(x)\leq z\}\leq f_{z,\varepsilon}(x)
                  \leq\mathbf 1\{M(x)\leq z+2\varepsilon\}.
  \label{eq:supp-smooth}
\end{equation}
The chain rule and \eqref{eq:supp-derivatives} yield
\begin{equation}
\begin{aligned}
  H_2&:=\sup_{x,z}\sum_{j,k}|\partial_{jk}f_{z,\varepsilon}(x)|
     \leq C(\varepsilon^{-2}+\beta\varepsilon^{-1})
     \leq CL_n\varepsilon^{-2},\\
  H_3&:=\sup_{x,z}\sum_{j,k,\ell}|\partial_{jk\ell}f_{z,\varepsilon}(x)|
     \leq C(\varepsilon^{-3}+\beta\varepsilon^{-2}
                             +\beta^2\varepsilon^{-1})
     \leq CL_n^2\varepsilon^{-3}.
\end{aligned}
\label{eq:supp-H}
\end{equation}
Both bounds are uniform in $z$.

\paragraph{Lindeberg replacement.}
We use a simple Lindeberg type argument. We treat the Taylor expansions for small and large values of the random variables separately. For their small part we use a cubic remainder bound. The complementary large parts are handled by a quadratic bound and a tail estimate. For $f=f_{z,\varepsilon}$, define
\[
 R_f(w,h)=f(w+h)-f(w)-Df(w)[h]-\tfrac12D^2f(w)[h,h].
\]
The integral remainder formula gives
\[
 R_f(w,h)=\int_0^1(1-s)
        \{D^2f(w+sh)-D^2f(w)\}[h,h]\,ds.
\]
Bounding the two Hessians separately gives
$|R_f(w,h)|\leq H_2\|h\|_\infty^2$. Alternatively, to obtain the cubic remainder, observe that
\[
  \big|\{D^2f(w+sh)-D^2f(w)\}[h,h]\big|
       \leq sH_3\|h\|_\infty^3,
\]
so that integration gives
\begin{equation}
  |R_f(w,h)|\leq
      \min\left\{H_2\|h\|_\infty^2,\frac{H_3}{6}\|h\|_\infty^3\right\}.
  \label{eq:supp-rem}
\end{equation}

To replace the summands successively, set
\[
  W_i=\frac{1}{\sqrt n}
      \left(\sum_{s<i}V_s+\sum_{s>i}U_s\right).
\]
The vector $W_i$ is independent of both $U_i$ and $V_i$, and
\begin{equation}
 \mathbb E f(S_n)-\mathbb E f(Z_n)
 =\sum_{i=1}^n\mathbb E
    \bigl[f(W_i+n^{-1/2}U_i)-f(W_i+n^{-1/2}V_i)\bigr].
 \label{eq:supp-telescope}
\end{equation}
Conditionally on $W_i$, the linear terms cancel because
$\mathbb E U_i=\mathbb E V_i=0$. The quadratic terms cancel because
\[
\begin{aligned}
 &\mathbb E\!\left[D^2 f(W_i)[U_i,U_i]-D^2 f(W_i)[V_i,V_i]
                  \,\middle|\,W_i\right]\\
 &\hspace{2em}=
   \sum_{j,\ell}\partial_{j\ell} f(W_i)
    \{\mathbb E[U_{ij}U_{i\ell}]-\mathbb E[V_{ij}V_{i\ell}]\}=0 .
\end{aligned}
\]

Fix a deterministic cutoff $b>0$. For $U_i$, we use the cubic bound in
\eqref{eq:supp-rem} on $\{Q_i\leq b\}$ and the quadratic bound on its
complement. For $V_i$ we only use the cubic bound. Summing over $i$
and applying \eqref{eq:supp-H} gives
\begin{equation}
\begin{aligned}
 D_n(\varepsilon)
 &:=\sup_{z\in\mathbb R}
    |\mathbb E f_{z,\varepsilon}(S_n)-\mathbb E f_{z,\varepsilon}(Z_n)|\\
 &\leq \frac{CL_n^2}{\varepsilon^3\sqrt n}
       \bigl\{\mathbb E[Q^3\mathbf 1\{Q\leq b\}]+\mathbb E Q_G^3\bigr\}
       +\frac{CL_n}{\varepsilon^2}\mathbb E[Q^2\mathbf 1\{Q>b\}].
\end{aligned}
\label{eq:supp-trunc}
\end{equation}
Define $H(u)=\sup_{P\in\mathcal P}\mathbb E_P[Q^2\mathbf 1\{Q>u\}]$.
Taking $b=n^{1/4}$ and using
$\mathbb E[Q^3\mathbf 1\{Q\leq b\}]\leq b\mathbb E Q^2$ in
\eqref{eq:supp-trunc}, we obtain
\begin{equation}
 D_n(\varepsilon)\leq C\left\{
     \frac{L_n^2 n^{-1/4}}{\varepsilon^3}
     +\frac{L_n H(n^{1/4})}{\varepsilon^2}\right\}.
 \label{eq:supp-D}
\end{equation}

\paragraph{Removing the smoothing.}
Let $M_{G,n}=M(Z_n)$. We now control the probability that $M_{G,n}$ lies
within the error introduced by smoothing. The coordinate variances of
$Z_n$ equal one, and $\mathbb E M_{G,n}\leq\mathbb E Q_G$.
Consequently, the equal-variance case of the anti-concentration
inequality of \citet[Theorem~3]{chernozhukov:chetverikov:kato:2015} gives
\begin{equation}
  \sup_{z\in\mathbb R}P(|M_{G,n}-z|\leq u)\leq Cu,\qquad u>0,
  \label{eq:supp-ac}
\end{equation}
uniformly in $n$ and $P$.

Applying \eqref{eq:supp-smooth} at $z$ and $z-2\varepsilon$ yields
\[
\begin{aligned}
 P(M_{G,n}\leq z-2\varepsilon)-D_n(\varepsilon)
    &\leq P(M(S_n)\leq z)\\
    &\leq P(M_{G,n}\leq z+2\varepsilon)+D_n(\varepsilon).
\end{aligned}
\]
Thus, writing
$\rho_n=\sup_z|P(M(S_n)\leq z)-P(M_{G,n}\leq z)|$,
equations \eqref{eq:supp-D} and \eqref{eq:supp-ac} imply
\begin{equation}
 \rho_n\leq C\left\{
     \frac{L_n^2 n^{-1/4}}{\varepsilon^3}
     +\frac{L_n H(n^{1/4})}{\varepsilon^2}
     +\varepsilon\right\}.
 \label{eq:supp-rho}
\end{equation}
It remains to choose $\varepsilon$ so that all terms in
\eqref{eq:supp-rho} vanish. The moment assumption gives
\[
  H(u)\leq u^{-\delta}\sup_{P\in\mathcal P}\mathbb E_P Q^{2+\delta}.
\]
Since $d\leq 2m\leq 2Cn^\kappa$, we have $L_n=O(\log n)$, and hence
\[
  r_n:=L_n^2 n^{-1/4}+L_n H(n^{1/4})\longrightarrow0.
\]
For sufficiently large $n$, choose $\varepsilon_n=r_n^{1/4}$. The first
two terms in \eqref{eq:supp-rho} are then bounded by $r_n^{1/4}$ and
$r_n^{1/2}$, respectively. The third term also tends to zero. This
proves \eqref{eq:gap}, i.e.
\begin{equation}
 \max_{k\le K}\sup_{P\in\PP}\sup_{z\in\mathbb R}
 \left|P\!\left(\max_{j\in J_k}|S_{nj}|\le z\right)-
       P\!\left(\max_{j\in J_k}|G_P(t_j)|\le z\right)\right|=o(1),
 \label{eq:gap2}
\end{equation}
upon taking $J=J_k$. Taking $J=\{1,\ldots,m\}$ in the same argument gives the approximation for the full grid maximum. Since the Gaussian counterpart  of the full grid maximum is stochastically bounded, it follows that
$\max_{j\leq m}|S_{nj}|=O_P(1)$.

\paragraph{Estimating the Gaussian law.}
Write $R=(\rho_{j\ell})$ and $\widehat R=(\hat\rho_{j\ell})$ for the
population and sample correlation matrices on the grid. The centered sample covariance of the standardized observations has
entries
\[
  \widetilde R_{j\ell}
    =n^{-1}\sum_{i=1}^n\zeta_{ij}\zeta_{i\ell}
       -\bar\zeta_j\bar\zeta_\ell.
\]
where $\zeta_{ij}=\zeta_i(t_j)$ and $\bar\zeta_j=n^{-1}\sum_i\zeta_{ij}$.
We first bound the error in the uncentered sum. For $b=n^{1/8}$ the
products $\zeta_{ij}\zeta_{i\ell}\mathbf 1\{Q_i\leq b\}$ are bounded in
absolute value by $b^2$. Hoeffding's inequality and a union bound over
the $m^2$ pairs give
\[
 \max_{j,\ell}\left|
 \frac1n\sum_{i=1}^n
 \Bigl(\zeta_{ij}\zeta_{i\ell}\mathbf 1\{Q_i\leq b\}
   -\mathbb E[\zeta_{ij}\zeta_{i\ell}\mathbf 1\{Q_i\leq b\}]\Bigr)
 \right|=O_P\!\left(b^2\sqrt{\frac{\log(2m)}{n}}\right).
\]
For the omitted products the corresponding maximum is bounded by
\[
  n^{-1}\sum_{i=1}^n Q_i^2\mathbf 1\{Q_i>b\}
       +\mathbb E[Q^2\mathbf 1\{Q>b\}]=O_P(b^{-\delta})
\]
by Markov's inequality. Finally,
$\max_j|\bar\zeta_j|^2=n^{-1}\max_j|S_{nj}|^2=O_P(n^{-1})$.
Combining these estimates gives
\[
  \|\widetilde R-R\|_{\max}=O_P(s_n),\qquad
  s_n=n^{-1/4}\sqrt{\log(2m)}+n^{-\delta/8}+n^{-1},
\]
where $\|\cdot\|_{\max}$ denotes the largest absolute entry.

The diagonal entries of $R$ equal one, whereas
$\widetilde R_{jj}=\hat\sigma^2(t_j)/\sigma_P^2(t_j)$.
In particular, with probability tending to one uniformly in $P$, all
these entries lie in $[1/2,3/2]$. On this event
$\hat\rho_{j\ell}=\widetilde R_{j\ell}/
(\widetilde R_{jj}\widetilde R_{\ell\ell})^{1/2}$, and therefore
\begin{equation}
  \Delta_n:=\|\widehat R-R\|_{\max}=O_P(s_n),\qquad
  \max_j\left|\frac{\hat\sigma(t_j)}{\sigma_P(t_j)}-1\right|
       =O_P(s_n).
  \label{eq:supp-scales}
\end{equation}
In what follows we work on the event that all estimated scales are
positive. Its complement has probability tending to zero uniformly in $P$.

Conditionally on the observations, the multiplier vector is centered
Gaussian, since it is a linear transformation of the independent
standard normal multipliers. Its conditional covariance is
\[
  \mathbb E^*[Z_j^*Z_\ell^*]
    =\frac{n^{-1}\sum_{i=1}^n
       \{X_i(t_j)-\hat\mu_n(t_j)\}\{X_i(t_\ell)-\hat\mu_n(t_\ell)\}}
       {\hat\sigma(t_j)\hat\sigma(t_\ell)}
    =\hat\rho_{j\ell}.
\]
Fix $J=J_k$ and write $F_k$ for the distribution function of
$\max_{j\in J_k}|G_P(t_j)|$ and $F_k^*$ for the conditional distribution
function of $\max_{j\in J_k}|Z_j^*|$. The dependence of $F_k$ on $n$
and $P$ is omitted in what follows. Conditionally on the data, apply the Gaussian comparison inequality of
\citet[Theorem~2]{chernozhukov:chetverikov:kato:2015} to the vectors
\[
  \bigl(\pm Z_j^*\bigr)_{j\in J_k}
  \qquad\text{and}\qquad
  \bigl(\pm G_P(t_j)\bigr)_{j\in J_k},
\]
where each coordinate is included with both signs. Their maxima have
distribution functions $F_k^*$ and $F_k$, respectively. Both vectors
have unit marginal variances and dimension at most $2m$, and the
largest absolute difference between corresponding covariance entries
is at most $\Delta_n$. The comparison inequality therefore gives
\begin{equation}
  \max_{k\leq K}\sup_{z\in\mathbb R}|F_k^*(z)-F_k(z)|=o_P(1)
  \label{eq:supp-fit}
\end{equation}
uniformly over $P\in\mathcal P$, since \eqref{eq:supp-scales} gives
$\Delta_n=O_P(s_n)$ and $s_n\log^2(2m)\to0$.

It remains to replace the population standard deviations in the sample
maximum. Write
\[
  T_k=\max_{j\in J_k}
       \frac{\sqrt n\,|\hat\mu_n(t_j)-\mu_P(t_j)|}{\hat\sigma(t_j)}.
\]
By \eqref{eq:supp-scales} and the full-grid bound already proved,
\[
  \max_{k\leq K}\left|T_k-\max_{j\in J_k}|S_{nj}|\right|
  \leq \max_{j\leq m}|S_{nj}|
       \max_{j\leq m}\left|\frac{\sigma_P(t_j)}{\hat\sigma(t_j)}-1\right|
  =o_P(1).
\]
Write $M_{nk}=\max_{j\in J_k}|S_{nj}|$. For any fixed $u>0$, the
preceding bound gives
\[
  \eta_n(u):=\sup_{P\in\mathcal P}
    P\!\left(\max_{k\leq K}|T_k-M_{nk}|>u\right)\longrightarrow0.
\]
On the event $|T_k-M_{nk}|\leq u$, we have
\[
  \{M_{nk}\leq z-u\}\subseteq\{T_k\leq z\}
                       \subseteq\{M_{nk}\leq z+u\}.
\]
Consequently,
\[
  P(M_{nk}\leq z-u)-\eta_n(u)
  \leq P(T_k\leq z)
  \leq P(M_{nk}\leq z+u)+\eta_n(u).
\]
By \eqref{eq:gap}, the two probabilities involving $M_{nk}$ equal
$F_k(z-u)$ and $F_k(z+u)$, respectively, up to an $o(1)$ term
uniform in $P,k$ and $z$. Moreover, \eqref{eq:supp-ac} gives
$F_k(z+u)-F_k(z-u)\leq Cu$ uniformly in the same quantities. Hence,
for every fixed $u>0$,
\[
  \limsup_{n\to\infty}\max_{k\leq K}\sup_{P\in\mathcal P}\sup_z
    |P(T_k\leq z)-F_k(z)|\leq Cu.
\]
Letting $u\downarrow0$ yields
\begin{equation}
  \max_{k\leq K}\sup_{P\in\mathcal P}\sup_z
    |P(T_k\leq z)-F_k(z)|=o(1).
  \label{eq:supp-stud}
\end{equation}

\paragraph{Calibration and interpolation.}
We first use \eqref{eq:supp-fit} to sandwich the conditional multiplier
quantile by population quantiles, giving the desired local and global coverage bounds over the grid. Coverage over the continuous interval follows afterwards by an elementary interpolation argument. Coverage for the crossing bands by set inclusion. Finally we conclude the argument by bounding the width of the multiplier band.\\

Let $p_k=1-\alpha|I_k|$
and write $Q_k(p)=\inf\{z:F_k(z)\geq p\}$ for the population
quantile. The multiplier
critical value can then be written analogously as
\[
  q_k^{\rm M}=\inf\{z:F_k^*(z)\geq p_k\}.
\]
Fix $\eta>0$ such that $0<p_k-\eta<p_k+\eta<1$ for every $k$.
By \eqref{eq:supp-fit}, the event
\[
  \max_{k\leq K}\sup_z|F_k^*(z)-F_k(z)|<\eta
\]
has probability tending to one uniformly in $P$. On this event,
\begin{equation}
  Q_k(p_k-\eta)\leq q_k^{\rm M}\leq Q_k(p_k+\eta),
  \qquad k=1,\ldots,K.
  \label{eq:supp-quantiles}
\end{equation}
The bounds in \eqref{eq:supp-quantiles} are deterministic for each
$P$ and $n$, so we may apply \eqref{eq:supp-stud} to both sides of the inequality chain, yielding   \[
  p_k-\eta-o(1)\leq P\{T_k\leq q_k^{\rm M}\}
                  \leq p_k+\eta+o(1)
\]
uniformly in $P$ and $k$. As $\eta$ was arbitrary we obtain the desired coverage over the grid.

To extend coverage from the grid to the whole interval, let
\[
  d_n=\sqrt n\,\sup_{P\in\mathcal P}
            \|\mu_P-\mathcal I_m\mu_P\|_\infty,\qquad
  \underline\sigma=\inf_{P,t}\sigma_P(t),\qquad
  \gamma_n=2d_n/\underline\sigma .
\]
By the interpolation assumption, $d_n\to0$ and hence $\gamma_n\to0$.
Moreover, \eqref{eq:supp-scales} gives
$\min_j\hat\sigma(t_j)\geq\underline\sigma/2$ with probability
tending to one uniformly in $P$. On this event, suppose that
$T_k\leq q_k^{\rm M}-\gamma_n$. Then for every $j\in J_k$,
\[
  |\hat\mu_n(t_j)-\mu_P(t_j)|
  \leq \frac{(q_k^{\rm M}-\gamma_n)\hat\sigma(t_j)}{\sqrt n}
  \leq \frac{c_j\hat\sigma(t_j)}{\sqrt n}-\frac{d_n}{\sqrt n},
\]
where $c_j=\max_{h:\,j\in J_h}q_h^{\rm M}$. We will now use smoothness to extend this bound to the whole interval. Between two successive grid points, the band limits and $\mathcal I_m\mu_P$ are obtained by linear interpolation with the
same weights.  Write $\ell_n$ and $u_n$ for the lower and upper limits of the
multiplier band. For $t\in I_k$, choose $j$ such that
$t\in[t_j,t_{j+1}]$ and $j,j+1\in J_k$. Define
$\lambda=(t-t_j)/(t_{j+1}-t_j)$. The bounds at $t_j$ and $t_{j+1}$ give
\[
\begin{aligned}
  \ell_n(t)
  &=(1-\lambda)\ell_n(t_j)+\lambda\ell_n(t_{j+1})
    \leq (\mathcal I_m\mu_P)(t)-d_n/\sqrt n,\\
  u_n(t)
  &=(1-\lambda)u_n(t_j)+\lambda u_n(t_{j+1})
    \geq (\mathcal I_m\mu_P)(t)+d_n/\sqrt n.
\end{aligned}
\]
Since $|\mu_P(t)-(\mathcal I_m\mu_P)(t)|\leq d_n/\sqrt n$, we have
$\ell_n(t)\leq\mu_P(t)\leq u_n(t)$ for every $t\in I_k$ whenever
$T_k\leq q_k^{\rm M}-\gamma_n$ and
$\min_j\hat\sigma(t_j)\geq\underline\sigma/2$.

Combining this implication with the lower bound in
\eqref{eq:supp-quantiles} gives, uniformly in $P$ and $k$,
\[
\begin{aligned}
 P\{\mu_P(t)\in C_n^{\rm M}(t)\text{ for all }t\in I_k\}
 &\geq P\{T_k\leq Q_k(p_k-\eta)-\gamma_n\}-o(1)\\
 &\geq F_k\bigl(Q_k(p_k-\eta)-\gamma_n\bigr)-o(1)\\
 &\geq p_k-\eta-C\gamma_n-o(1).
\end{aligned}
\]
The second inequality follows from \eqref{eq:supp-stud}. For the
third, \eqref{eq:supp-ac} gives
$F_k(z)-F_k(z-\gamma_n)\leq C\gamma_n$ at
$z=Q_k(p_k-\eta)$, where $F_k(z)=p_k-\eta$.
Since $\gamma_n\to0$, taking the lower limit in $n$ and then
letting $\eta\downarrow0$ gives the claimed regional coverage for
the multiplier band.\\

For the crossing band, recall that $1-F_k^*(q)\leq D_k(q)$.
Since $D_k(q_k^{\rm C})\leq\alpha|I_k|$, we have
$F_k^*(q_k^{\rm C})\geq p_k$ and hence $q_k^{\rm C}\geq q_k^{\rm M}$
for every $k$. The crossing band therefore contains the multiplier
band at each grid point. Linear interpolation preserves this
containment between grid points, so the same regional coverage bound
holds for the crossing band. Finally, summing the regional
noncoverage bounds over $k$ and using $\sum_{k=1}^K|I_k|=1$ gives
global coverage.

It remains to bound the width of the multiplier band. For every $k$,
\[
  \max_{j\in J_k}|G_P(t_j)|
  \leq \sup_{t\in[0,1]}|G_P(t)|=Q_G.
\]
Since $\sup_P\mathbb E Q_G<\infty$ and
$\min_k(1-p_k-\eta)>0$, Markov's inequality gives a uniform bound
on $Q_k(p_k+\eta)$. The upper bound in \eqref{eq:supp-quantiles}
therefore gives $\max_k q_k^{\rm M}=O_P(1)$. The moment assumption
also gives $\sup_{P,t}\sigma_P(t)<\infty$, so that
$\max_j\hat\sigma(t_j)=O_P(1)$ by \eqref{eq:supp-scales}.
Since the width between two successive grid points is a convex
combination of the widths at those points, we obtain
\[
  \sup_{t\in[0,1]}\operatorname{length}\bigl(C_n^{\rm M}(t)\bigr)
  \leq \frac{2}{\sqrt n}\max_{k\leq K}q_k^{\rm M}
                         \max_{j\leq m}\hat\sigma(t_j)
  =O_P(n^{-1/2})
\]
uniformly over $P\in\mathcal P$, as claimed.

\paragraph{Width and limiting calibration of the crossing band.}
We first establish the convergence of the critical values for
fixed $P\in\mathcal P$ and $k\in\{1,\ldots,K\}$, and then use
this result to characterize when the crossing band attains
parametric width uniformly over $\mathcal P$. The argument for fixed $P$ consists of two steps. We first show that 
using the length based on the estimated correlations is asymptotically the same as using the true correlations. In a second step we relate the discrete crossings to the length functional by noting that small grid-widths imply that crossing probabilities are essentially proportional to the length functional.

Throughout the
first part of the argument we suppress the dependence on $P$
and write $L_k=L_{P,k}$. Recall that the canonical metric of $G_P$ is given by
\[
  d(s,t)=\{\mathbb E|G_P(s)-G_P(t)|^2\}^{1/2}
        =\sqrt{2\{1-\rho(s,t)\}}.
\]
Write
\[
  L_m=\sum_{j=\ell_k+1}^{r_k}\sqrt{2(1-\rho_{j-1,j})},
  \qquad
  \hat L_m=\sum_{j=\ell_k+1}^{r_k}
                   \sqrt{2(1-\hat\rho_{j-1,j})}.
\]
We will first show that $\hat L_m\to_P L_k$, where convergence
to infinity is understood in probability.

By continuity of the covariance function and the positive lower
bound on the marginal variances, $G_P$ is mean-square continuous.
To see that $L_m\to L_k$, take any fixed partition
$\Pi=\{s_1,\ldots,s_v\}$ of $I_k$ and let $t_{j_l}$ be a grid
point closest to $s_l$ in $I_k$. Since $h_m\to0$, we have
$t_{j_l}\to s_l$ for every $l$. Moreover, for sufficiently
large $m$ the grid points so obtained are strictly ordered.
By the triangle inequality,
\[
  L_m\geq\sum_{l=2}^v d(t_{j_{l-1}},t_{j_l})
       \longrightarrow \sum_{l=2}^v d(s_{l-1},s_l).
\]
Since $\Pi$ was arbitrary and $L_m\leq L_k$ by definition,
it follows that $L_m\to L_k$. The argument applies also if
$L_k=\infty$.

We next show that replacing the population correlations by
their empirical counterparts preserves this convergence.
Recall the standardized observations $\zeta_i$ introduced
at the beginning of the proof and write
\[
  Y_n(t)=\frac{1}{\sqrt n}
  \bigl(\zeta_i(t)-\bar\zeta_n(t)\bigr)_{i=1}^n,
  \qquad
  \bar\zeta_n(t)=\frac1n\sum_{i=1}^n\zeta_i(t).
\]
Observe that
\[
  \|Y_n(t_j)\|_2^2
  =\widetilde R_{jj}
  =\frac{\hat\sigma^2(t_j)}{\sigma_P^2(t_j)}.
\]
On the event that all $\hat \sigma^2(t_j)$ are positive, define
\[
  \hat d(s,t)=
  \left\|
    \frac{Y_n(s)}{\|Y_n(s)\|_2}
    -\frac{Y_n(t)}{\|Y_n(t)\|_2}
  \right\|_2
\]
for grid points $s$ and $t$. In particular,
\[
  \hat d(t_j,t_l)=\sqrt{2(1-\hat\rho_{jl})},
  \qquad
  \hat L_m=\sum_{j=\ell_k+1}^{r_k}
                  \hat d(t_{j-1},t_j).
\]
The consistency of the empirical correlations established in
\eqref{eq:supp-scales} gives
\[
  \max_{j,l\leq m}
  |\hat d(t_j,t_l)-d(t_j,t_l)|
  \leq\sqrt{2\Delta_n}=o_P(1).
\]

For a fixed partition $\Pi=\{s_1,\ldots,s_v\}$ and its grid
approximation as above, the triangle inequality for $\hat d$
gives
\[
\begin{aligned}
  \hat L_m
  &\geq\sum_{l=2}^v\hat d(t_{j_{l-1}},t_{j_l})\\
  &\geq\sum_{l=2}^v d(t_{j_{l-1}},t_{j_l})
       -(v-1)\sqrt{2\Delta_n}\\
  &=\sum_{l=2}^v d(s_{l-1},s_l)+o_P(1).
\end{aligned}
\]
For every $M<L_k$ we can choose $\Pi$ such that the last
sum exceeds $M$. Consequently,
\begin{equation}\label{eq:supp-length-lower}
  P(\hat L_m\geq M)\longrightarrow1,
  \qquad M<L_k.
\end{equation}
This already proves the desired convergence if $L_k=\infty$.

For the corresponding upper bound, suppose that $L_k<\infty$
and define
\[
  A_m=\sum_{j=\ell_k+1}^{r_k}
             \|Y_n(t_j)-Y_n(t_{j-1})\|_2.
\]
Since the $\zeta_i$ are independent copies of a centered
process with covariance function $\rho$, we have
\[
\begin{aligned}
  \mathbb E\|Y_n(t_j)-Y_n(t_{j-1})\|_2^2
  &=\left(1-\frac1n\right)
    \mathbb E|\zeta_1(t_j)-\zeta_1(t_{j-1})|^2\\
  &=\left(1-\frac1n\right)d^2(t_{j-1},t_j).
\end{aligned}
\]
Thus Jensen's inequality gives
\begin{equation}\label{eq:supp-length-expectation}
  \mathbb E A_m
  \leq\left(1-\frac1n\right)^{1/2}L_m
  \leq L_k.
\end{equation}
Moreover, for any two nonzero vectors $x,y$,
\[
\begin{aligned}
  \left\|\frac{x}{\|x\|_2}
          -\frac{y}{\|y\|_2}\right\|_2^2
  &=\frac{\|x-y\|_2^2-(\|x\|_2-\|y\|_2)^2}
          {\|x\|_2\|y\|_2}\\
  &\leq\frac{\|x-y\|_2^2}{\|x\|_2\|y\|_2}.
\end{aligned}
\]
Applying this inequality to successive grid points, we obtain
\begin{equation}\label{eq:supp-length-upper}
  \hat L_m
  \leq\frac{A_m}{\min_{j\leq m}\|Y_n(t_j)\|_2}
  =\{1+o_P(1)\}A_m,
\end{equation}
where the equality follows from \eqref{eq:supp-scales}.

By \eqref{eq:supp-length-lower} and
\eqref{eq:supp-length-upper}, we have
$P(A_m\geq L_k-\varepsilon)\to1$ for every $\varepsilon>0$.
In particular, $(L_k-A_m)_+\to_P0$. Since this quantity is
bounded by $L_k$, its expectation also converges to zero.
On the other hand, by \eqref{eq:supp-length-expectation},
\[
\begin{aligned}
  \mathbb E(A_m-L_k)_+
  &=\mathbb E(A_m-L_k)+\mathbb E(L_k-A_m)_+\\
  &\leq\mathbb E(L_k-A_m)_+\longrightarrow0.
\end{aligned}
\]
It follows that $\mathbb E|A_m-L_k|\to0$ and hence
$A_m\to_P L_k$. Combining this with
\eqref{eq:supp-length-lower} and \eqref{eq:supp-length-upper}
gives
\begin{equation}\label{eq:supp-length-consistency}
  \hat L_m\to_P L_k.
\end{equation}

We now relate $\hat L_m$ to the crossing functional $D_k$.
For a bivariate standard Gaussian vector $(U,V)$ with correlation
$\rho$, write
\[
  p_\rho(q)=P(|U|\leq q,\ |V|>q).
\]
Denoting the bivariate Gaussian distribution and density functions
by $\Phi_2$ and $\phi_2$, respectively, we have
\[
\begin{aligned}
  P(|U|\leq q,\ |V|\leq q)
  &=\Phi_2(q,q;\rho)-\Phi_2(-q,q;\rho)\\
  &\quad-\Phi_2(q,-q;\rho)+\Phi_2(-q,-q;\rho).
\end{aligned}
\]
Using $\partial_\rho\Phi_2(x,y;\rho)=\phi_2(x,y;\rho)$
and the symmetry of the Gaussian density gives
\[
\begin{aligned}
  \frac{\partial}{\partial\rho}
     P(|U|\leq q,\ |V|\leq q)
  &=2\{\phi_2(q,q;\rho)-\phi_2(q,-q;\rho)\}\\
  &=\frac{1}{\pi\sqrt{1-\rho^2}}
      \left\{e^{-q^2/(1+\rho)}
                  -e^{-q^2/(1-\rho)}\right\}.
\end{aligned}
\]
Since $p_\rho(q)=P(|U|\leq q)-P(|U|\leq q,|V|\leq q)$
and $p_1(q)=0$, integration with respect to the correlation
yields
\begin{equation}\label{eq:supp-crossing-integral}
  p_\rho(q)=\frac1\pi\int_\rho^1
  \frac{e^{-q^2/(1+r)}-e^{-q^2/(1-r)}}
       {\sqrt{1-r^2}}\,dr.
\end{equation}
The formula extends to $\rho=\pm1$ by continuity.

Fix $0<q_0<q_1<\infty$. As $\rho\uparrow1$, uniformly over
$r\in[\rho,1)$ and $q\in[q_0,q_1]$, we have
\[
  e^{-q^2/(1+r)}=e^{-q^2/2}\{1+o(1)\},
  \qquad
  e^{-q^2/(1-r)}=o(1).
\]
Since $e^{-q^2/2}$ is bounded away from zero on $[q_0,q_1]$
and
\[
  \int_\rho^1\frac{dr}{\sqrt{1-r^2}}
  =\arccos(\rho)\sim\sqrt{2(1-\rho)},
\]
it follows from \eqref{eq:supp-crossing-integral} that
\begin{equation}\label{eq:supp-crossing-expansion}
  p_\rho(q)=\frac{\sqrt{2(1-\rho)}}{\pi}
            e^{-q^2/2}\{1+o(1)\},
\end{equation}
uniformly over $q\in[q_0,q_1]$.

By uniform continuity of $\rho$ for fixed $P$ and
\eqref{eq:supp-scales}, we have
\[
\begin{aligned}
  \max_{2\leq j\leq m}(1-\hat\rho_{j-1,j})
  &\leq\max_{2\leq j\leq m}(1-\rho_{j-1,j})+\Delta_n\\
  &=o_P(1).
\end{aligned}
\]
We may therefore apply \eqref{eq:supp-crossing-expansion}
simultaneously to all summands of $D_k(q)$. Since the
summands are nonnegative, summation preserves the relative
error bound and we obtain
\begin{equation}\label{eq:supp-crossing-limit}
  D_k(q)=2\{1-\Phi(q)\}
         +\frac{\hat L_m}{\pi}e^{-q^2/2}\{1+o_P(1)\},
\end{equation}
locally uniformly in $q>0$.

Suppose first that $L_k<\infty$. By
\eqref{eq:supp-length-consistency} and
\eqref{eq:supp-crossing-limit}, $D_k$ converges locally
uniformly in probability on $(0,\infty)$ to
\[
  D_{P,k}(q)=2\{1-\Phi(q)\}
             +\frac{L_k}{\pi}e^{-q^2/2}.
\]
The limiting function is continuous, strictly decreasing
on $(0,\infty)$ and converges to zero as $q\to\infty$.
Since its value at zero is at least one, there is a unique
positive solution $q_{P,k}$ of
$D_{P,k}(q_{P,k})=\alpha_k$.

To establish convergence of the estimated critical value,
observe that
\[
  D_k(q)\geq2\{1-\Phi(q)\},
  \qquad
  q_k^{\rm C}\geq\Phi^{-1}(1-\alpha_k/2)=:q_{0,k}>0.
\]
For every $\varepsilon>0$, strict monotonicity of $D_{P,k}$
and local uniform convergence imply that, with probability
tending to one,
\[
  D_k(q)>\alpha_k
  \quad\text{for all }q\in[q_{0,k},q_{P,k}-\varepsilon],
  \qquad
  D_k(q_{P,k}+\varepsilon)<\alpha_k.
\]
By the definition of $q_k^{\rm C}$,
this gives
\[
  P(|q_k^{\rm C}-q_{P,k}|\leq\varepsilon)\longrightarrow1.
\]

Suppose next that $L_k=\infty$. Since $\hat L_m\to_P\infty$,
\eqref{eq:supp-crossing-limit} implies, for every fixed
$M>q_{0,k}$, that
\[
  \inf_{q\in[q_{0,k},M]}D_k(q)\to_P\infty.
\]
Together with the lower bound $q_k^{\rm C}\geq q_{0,k}$,
this gives $P(q_k^{\rm C}>M)\to1$ and hence
$q_k^{\rm C}\to_P\infty$, as claimed.

\paragraph{Uniform width bounds for the crossing bands}
Suppose that $\sup_{P\in\mathcal P}\max_k L_{P,k}<\infty$.
The expectation bound \eqref{eq:supp-length-expectation}
and Markov's inequality then give $A_m=O_P(1)$ uniformly
over $P$ and $k$. Since \eqref{eq:supp-scales} also holds uniformly over $P$,
\eqref{eq:supp-length-upper} gives $\hat L_m=O_P(1)$
uniformly over $P$ and $k$.

Using \eqref{eq:supp-crossing-integral} we obtain, for
every $\rho\in[-1,1]$ and $q\geq0$,
\[
\begin{aligned}
  p_\rho(q)
  &\leq\frac{e^{-q^2/2}}{\pi}
          \int_\rho^1\frac{dr}{\sqrt{1-r^2}}\\
  &=\frac{\arccos(\rho)}{\pi}e^{-q^2/2}\\
  &\leq\frac12\sqrt{2(1-\rho)}e^{-q^2/2},
\end{aligned}
\]
where the last inequality follows from
$\arcsin(x)\leq\pi x/2$ for $x\in[0,1]$.
Consequently,
\[
  D_k(q)\leq2\{1-\Phi(q)\}
                  +\frac12\hat L_m e^{-q^2/2}.
\]
Since $\hat L_m=O_P(1)$ uniformly over $P$ and $k$, and
$\min_k\alpha_k>0$, we can make the right-hand side smaller
than $\alpha_k$ with arbitrarily high probability, uniformly
over $P$ and $k$, by choosing a sufficiently large
deterministic $q$. It follows that
$\max_k q_k^{\rm C}=O_P(1)$ uniformly over $P$.

As in the argument for the multiplier band, the width
between successive grid points is a convex combination
of the widths at those points. We thus obtain
\[
\begin{aligned}
  \sup_{t\in[0,1]}
    \operatorname{length}\bigl(C_n^{\rm C}(t)\bigr)
  &\leq\frac{2}{\sqrt n}
        \max_{k\leq K}q_k^{\rm C}
        \max_{j\leq m}\hat\sigma(t_j)\\
  &=O_P(n^{-1/2})
\end{aligned}
\]
uniformly over $P\in\mathcal P$.

Conversely, suppose that
$\sup_{P\in\mathcal P}\max_k L_{P,k}=\infty$.
From the characterization of the limiting critical values
established above, it follows that
\[
  \sup_{P\in\mathcal P}\max_k q_{P,k}=\infty.
\]
Recall that $\underline\sigma=\inf_{P,t}\sigma_P(t)>0$.
Since every interval contains grid points and the critical
value assigned to each such point is at least $q_k^{\rm C}$,
we have
\[
\begin{aligned}
  \sqrt n\sup_{t\in[0,1]}
     \operatorname{length}\bigl(C_n^{\rm C}(t)\bigr)
  &\geq2\min_{j\leq m}\hat\sigma(t_j)
          \max_{k\leq K}q_k^{\rm C}\\
  &\geq\underline\sigma\max_{k\leq K}q_k^{\rm C}
\end{aligned}
\]
with probability tending to one uniformly over $P$, where
the last inequality follows from \eqref{eq:supp-scales}.
For any fixed $M>0$ we can choose $P\in\mathcal P$ and $k$
such that $q_{P,k}>M/\underline\sigma$. By the pointwise
convergence $q_k^{\rm C}\to_P q_{P,k}$, we then have
\[
  P\left\{
    \sqrt n\sup_{t\in[0,1]}
    \operatorname{length}\bigl(C_n^{\rm C}(t)\bigr)>M
  \right\}\longrightarrow1.
\]
This precludes uniform stochastic boundedness of the
root-$n$ scaled maximal width and proves necessity.

\paragraph{Equivalence to Kak-Rice bounds}
Finally, suppose that the map $t\mapsto G_P(t)$ is absolutely
continuous as a map into $L^2$. By the arc-length formula
for absolutely continuous curves in a Hilbert space,
\[
  L_{P,k}
  =\int_{I_k}\|G_P'(t)\|_{L^2}\,dt
  =\int_{I_k}\{\mathbb E|G_P'(t)|^2\}^{1/2}\,dt.
\]
The derivative here is understood in the mean-square sense
and exists almost everywhere. Substituting this expression
into $D_{P,k}(q)$ yields
\[
  D_{P,k}(q)=2\{1-\Phi(q)\}
  +\frac{e^{-q^2/2}}{\pi}
       \int_{I_k}\{\mathbb E|G_P'(t)|^2\}^{1/2}\,dt,
\]
which is precisely the constant-threshold, two-sided
Gaussian Kac--Rice calibration functional of
\citet{liebl:reimherr:2023}.
Consequently, $q_{P,k}=q_{P,k}^{\rm KR}$ and the convergence
of the critical values established above gives
$q_k^{\rm C}-q_{P,k}^{\rm KR}\to_P0$.
This completes the proof.

\end{proof}

\section{Evaluation of coverage in the simulations}\label{sec:sim-evaluation}

For each model and sample size we generate $320$ independent data sets. Consider one such data set. Write $h(t_j)$ for the half-width of a given band construction at $t_j$ and $R_i=X_i-\hat\mu_n$ for the centered curves. Let $v_i=S_i^{-2}$ and $V=\sum_{i=1}^n v_i$. Conditional on the $R_i$ and $S_i$, we draw $512$ times from
\[
  M_b=\mu-\frac{1}{V}\sum_{i=1}^n v_iR_i+\frac{Y'_b}{\sqrt V},
  \qquad b=1,\ldots,512,
\]
where the $Y'_b$ are independent copies of $Y_i$, drawn independently
of the data. There is a simple reason for this construction: let $\mathcal D_r$ denote the sigma algebra generated by the centered curves, the factors $S_i$ and
the auxiliary noise for band construction in data set $r$, and let $C_{n,r}$ be the band
computed from this data set. Given $\mathcal D_r$, each $M_b$ has the
the same distribution as the sample mean. Hence, letting $N_r(I)=|\{\text{b } | \text{On the interval I }  \mu(\cdot) \text{ is covered by the band centered around } M_{b,r} \}|$, we have
\[
  \mathbb E\!\left[\frac{N_r(I)}{512}\,\middle|\,\mathcal D_r\right]
  =
  P\!\left\{\mu(t)\in C_{n,r}(t)\text{ for all }t\in I
       \,\middle|\,\mathcal D_r\right\}
\]
Taking expectations over $\mathcal D_r$, the law of total probability
gives
\[
  \mathbb E\!\left[\frac{N_r(I)}{512}\right]
  =P\!\left\{\mu(t)\in C_{n,r}(t)\text{ for all }t\in I\right\}
  =:p(I).
\]
We thus may estimate the unconditional coverage probability $p(I)$ by
\[
  \widehat p(I)=\frac{1}{320}\sum_{r=1}^{320}\frac{N_r(I)}{512}.
\]
Within each data set we use the same $512$ draws for all methods and
grids. This construction reduces the Monte Carlo error but saves a substantial amount of computation time. 

\putbib[fair_bands]

\end{bibunit}

\begin{thebibliography}{16}
\providecommand{\natexlab}[1]{#1}
\providecommand{\url}[1]{\texttt{#1}}
\expandafter\ifx\csname urlstyle\endcsname\relax
  \providecommand{\doi}[1]{doi: #1}\else
  \providecommand{\doi}{doi: \begingroup \urlstyle{rm}\Url}\fi

\bibitem[Bastian and Kutta(2026)]{bastian:kutta:2026}
P.~Bastian and T.~Kutta.
\newblock Simultaneous inference for partially observed functional time series,
  2026.
\newblock URL \url{https://arxiv.org/abs/2606.31269}.
\newblock arXiv:2606.31269.

\bibitem[Cao et~al.(2012)Cao, Yang, and Todem]{cao:yang:todem:2012}
G.~Cao, L.~Yang, and D.~Todem.
\newblock Simultaneous inference for the mean function based on dense
  functional data.
\newblock \emph{Journal of Nonparametric Statistics}, 24\penalty0 (2):\penalty0
  359--377, 2012.
\newblock \doi{10.1080/10485252.2011.638071}.

\bibitem[Choi and Reimherr(2018)]{choi:reimherr:2018}
H.~Choi and M.~Reimherr.
\newblock A geometric approach to confidence regions and bands for functional
  parameters.
\newblock \emph{Journal of the Royal Statistical Society, Series B},
  80\penalty0 (1):\penalty0 239--260, 2018.
\newblock \doi{10.1111/rssb.12239}.

\bibitem[Degras(2011)]{degras:2011}
D.~A. Degras.
\newblock Simultaneous confidence bands for nonparametric regression with
  functional data.
\newblock \emph{Statistica Sinica}, 21\penalty0 (4):\penalty0 1735--1765, 2011.
\newblock \doi{10.5705/ss.2009.207}.

\bibitem[Dette et~al.(2020)Dette, Kokot, and Aue]{dette:kokot:aue:2020}
H.~Dette, K.~Kokot, and A.~Aue.
\newblock Functional data analysis in the {Banach} space of continuous
  functions.
\newblock \emph{The Annals of Statistics}, 48\penalty0 (2):\penalty0
  1168--1192, 2020.
\newblock \doi{10.1214/19-AOS1842}.

\bibitem[Faraway(1997)]{faraway:1997}
J.~J. Faraway.
\newblock Regression analysis for a functional response.
\newblock \emph{Technometrics}, 39\penalty0 (3):\penalty0 254--261, 1997.
\newblock \doi{10.1080/00401706.1997.10485118}.

\bibitem[Giles(2015)]{giles:2015}
M.~B. Giles.
\newblock Multilevel {Monte Carlo} methods.
\newblock \emph{Acta Numerica}, 24:\penalty0 259--328, 2015.
\newblock \doi{10.1017/S096249291500001X}.

\bibitem[Goldsmith et~al.(2013)Goldsmith, Greven, and
  Crainiceanu]{goldsmith:greven:crainiceanu:2013}
J.~Goldsmith, S.~Greven, and C.~Crainiceanu.
\newblock Corrected confidence bands for functional data using principal
  components.
\newblock \emph{Biometrics}, 69\penalty0 (1):\penalty0 41--51, 2013.
\newblock \doi{10.1111/j.1541-0420.2012.01808.x}.

\bibitem[Hahn(1977)]{Hahn:1977}
M.~G. Hahn.
\newblock Conditions for sample-continuity and the central limit theorem.
\newblock \emph{The Annals of Probability}, 5\penalty0 (3):\penalty0 351--360,
  1977.
\newblock \doi{10.1214/aop/1176995796}.

\bibitem[Kraft(1988)]{kraft:1988}
D.~Kraft.
\newblock A software package for sequential quadratic programming.
\newblock Technical Report DFVLR-FB 88-28, Deutsche Forschungs- und
  Versuchsanstalt f{\"u}r Luft- und Raumfahrt, 1988.

\bibitem[Liebl and Reimherr(2023)]{liebl:reimherr:2023}
D.~Liebl and M.~Reimherr.
\newblock Fast and fair simultaneous confidence bands for functional
  parameters.
\newblock \emph{Journal of the Royal Statistical Society, Series B},
  85\penalty0 (3):\penalty0 842--868, 2023.
\newblock \doi{10.1093/jrsssb/qkad026}.

\bibitem[Pini and Vantini(2016)]{Pini:Vantini:2016}
A.~Pini and S.~Vantini.
\newblock The interval testing procedure: A general framework for inference in
  functional data analysis.
\newblock \emph{Biometrics}, 72\penalty0 (3):\penalty0 835--845, 2016.
\newblock \doi{10.1111/biom.12476}.

\bibitem[Sun et~al.(2026)Sun, Cai, and Hu]{sun:cai:hu:2026}
S.~Sun, L.~Cai, and Q.~Hu.
\newblock Statistical inference for mean function of partially observed
  functional time series.
\newblock \emph{Biometrics}, 82\penalty0 (2):\penalty0 ujag111, 2026.
\newblock \doi{10.1093/biomtc/ujag111}.

\bibitem[Talagrand(2021)]{talagrand:2021}
M.~Talagrand.
\newblock \emph{Upper and Lower Bounds for Stochastic Processes: Decomposition
  Theorems}, volume~60 of \emph{Ergebnisse der Mathematik und ihrer
  Grenzgebiete. 3. Folge}.
\newblock Springer, Cham, 2nd edition, 2021.
\newblock ISBN 978-3-030-82594-2.
\newblock \doi{10.1007/978-3-030-82595-9}.

\bibitem[Telschow et~al.(2022)Telschow, Davenport, and
  Schwartzman]{telschow:davenport:schwartzman:2022}
F.~J.~E. Telschow, S.~Davenport, and A.~Schwartzman.
\newblock Functional delta residuals and applications to simultaneous
  confidence bands of moment based statistics.
\newblock \emph{Journal of Multivariate Analysis}, 192:\penalty0 105085, 2022.
\newblock \doi{10.1016/j.jmva.2022.105085}.

\bibitem[Yao et~al.(2005)Yao, M{\"u}ller, and Wang]{yao:muller:wang:2005}
F.~Yao, H.-G. M{\"u}ller, and J.-L. Wang.
\newblock Functional data analysis for sparse longitudinal data.
\newblock \emph{Journal of the American Statistical Association}, 100\penalty0
  (470):\penalty0 577--590, 2005.
\newblock \doi{10.1198/016214504000001745}.

\end{thebibliography}


\begin{thebibliography}{4}
\providecommand{\natexlab}[1]{#1}
\providecommand{\url}[1]{\texttt{#1}}
\expandafter\ifx\csname urlstyle\endcsname\relax
  \providecommand{\doi}[1]{doi: #1}\else
  \providecommand{\doi}{doi: \begingroup \urlstyle{rm}\Url}\fi

\bibitem[Chernozhukov et~al.(2013)Chernozhukov, Chetverikov, and
  Kato]{chernozhukov:chetverikov:kato:2013}
V.~Chernozhukov, D.~Chetverikov, and K.~Kato.
\newblock {Gaussian} approximations and multiplier bootstrap for maxima of sums
  of high-dimensional random vectors.
\newblock \emph{The Annals of Statistics}, 41\penalty0 (6):\penalty0
  2786--2819, 2013.
\newblock \doi{10.1214/13-AOS1161}.

\bibitem[Chernozhukov et~al.(2015)Chernozhukov, Chetverikov, and
  Kato]{chernozhukov:chetverikov:kato:2015}
V.~Chernozhukov, D.~Chetverikov, and K.~Kato.
\newblock Comparison and anti-concentration bounds for maxima of {Gaussian}
  random vectors.
\newblock \emph{Probability Theory and Related Fields}, 162:\penalty0 47--70,
  2015.
\newblock \doi{10.1007/s00440-014-0565-9}.

\bibitem[Liebl and Reimherr(2023)]{liebl:reimherr:2023}
D.~Liebl and M.~Reimherr.
\newblock Fast and fair simultaneous confidence bands for functional
  parameters.
\newblock \emph{Journal of the Royal Statistical Society, Series B},
  85\penalty0 (3):\penalty0 842--868, 2023.
\newblock \doi{10.1093/jrsssb/qkad026}.

\bibitem[Talagrand(2021)]{talagrand:2021}
M.~Talagrand.
\newblock \emph{Upper and Lower Bounds for Stochastic Processes: Decomposition
  Theorems}, volume~60 of \emph{Ergebnisse der Mathematik und ihrer
  Grenzgebiete. 3. Folge}.
\newblock Springer, Cham, 2nd edition, 2021.
\newblock ISBN 978-3-030-82594-2.
\newblock \doi{10.1007/978-3-030-82595-9}.

\end{thebibliography}
\end{document}